\documentclass[%
reprint,
superscriptaddress,
noeprint,
 amsmath,amssymb,
 aps,
 prl,
raggedbottom,
]{revtex4-2}

\usepackage{graphicx}
\usepackage{dcolumn}
\usepackage{bm}
\usepackage[T1]{fontenc}
\usepackage{placeins}
\usepackage[hidelinks]{hyperref}
\usepackage[all]{hypcap}
\usepackage{url}
\usepackage{xcolor}
\usepackage{kotex}

\hypersetup{colorlinks=true, urlcolor=blue, citecolor=cyan, pdfborder={0 0 0}}

\begin{document}

\title{Ferrons from First Principles}

\author{Minkyu Park}
 \affiliation{Korea Institute for Advanced Study, Seoul 02455, Korea}
\author{Jinwoong Kim}
 \email{Contact author: jinwoongkim@kias.re.kr}
 \affiliation{Korea Institute for Advanced Study, Seoul 02455, Korea}
\author{Se Young Park}
 \affiliation{Department of Physics and Origin of Matter and Evolution of Galaxies Institute, Soongsil University, Seoul, 06978, Korea}
\affiliation{Korea Institute for Advanced Study, Seoul 02455, Korea}
\author{Young-Woo Son}
 \email{Contact author: hand@kias.re.kr}
 \affiliation{Korea Institute for Advanced Study, Seoul 02455, Korea}
\date{\today}

\begin{abstract}
Ferrons, elementary excitations carrying electric dipole moments, have recently emerged in ferroelectrics as electric counterparts of magnons. 
Here, we develop a first-principles theory of ferrons and compute their dipole moments throughout the Brillouin zone. 
We demonstrate that finite-field lattice dynamics yields the same dipole moments as a zero-field formulation based on second-order Born effective charges and lattice anharmonicity. 
Applying our theory to ferroelectrics and other noncentrosymmetric crystals, we uncover two distinct microscopic origins of the ferron dipole. 
The electronic contribution arises directly from second-order Born effective charges, whereas the lattice contribution is mediated by anharmonic coupling to infrared-active phonons. 
Either mechanism alone suffices, and both may contribute to the same excitation. 
We further elucidate how on-site and intersite Hubbard interactions modify ferron properties. 
Our findings establish that broken inversion symmetry permits ferrons even in the absence of ferroelectricity  and lattice anharmonicity.
\end{abstract}

\maketitle

Collective excitations of ordered matter encode microscopic interactions and govern macroscopic properties~\cite{Pines:1963}.
While magnons have long been recognized as elementary excitations of magnetic order, their electric counterparts in ferroelectrics~\cite{Rabe:2007}, termed ferrons, were introduced only recently~\cite{Bauer:2021,Bauer:2022,Bauer:2023}.
Ferrons have been investigated both theoretically~\cite{Tang:2022a,Tang:2022b,Lopez:2026} and experimentally~\cite{Wooten:2023,Choe:2026,Zhang:2026}, revealing their distinctive signatures in transport and lattice dynamics.
Ferrons are also closely related to electromagnons~\cite{Takahashi:2025,Castro:2025} and dynamical multiferroicity~\cite{Juraschek:2017}, with recent developments extending the concept to elementary excitations carrying both electric and magnetic moments~\cite{Tang:2026,Pols:2026}.

Unlike the magnetic moment of a magnon in a ferromagnet, the electric dipole moment of a ferron is generally nonuniversal, depending on the properties of the material and crystal momentum~\cite{Bauer:2022,Bauer:2023,Tang:2022a}. 
Although recent studies have addressed ferroic moments carried by lattice excitations~\cite{Pols:2026,Jung:2026}, the full momentum-resolved characteristics of ferrons and the microscopic mechanisms underlying their dipole moments remain largely unexplored. 
Whereas conventional Born effective charges (BEC) characterize the linear polarization response to atomic displacements~\cite{Rabe:2007}, the dipole moment carried by a ferron may involve higher-order polarization responses and lattice anharmonicity. 
Since neither nonlinear polarization responses nor lattice anharmonicity is exclusive to ferroelectrics, a question arises as to whether ferroelectric order is a prerequisite for the existence of ferrons.

The electric dipole moment of a ferron can be determined from the electric-field derivative of its excitation energy~\cite{Tang:2022a}, establishing a direct connection between ferron physics and first-principles lattice dynamics under finite electric fields~\cite{Umari:2002, Souza:2002}. 
A quantitative description requires an accurate treatment of electronic localization, interatomic hybridization, and their coupling to atomic displacements.
Density functional theory (DFT) calculations 
incorporating self-consistent on-site and intersite Hubbard interactions (DFT+$U$+$V$)~\cite{Lee:2020,Yang:2021,Choi:2025,Yang:2026} 
provide an improved description of these microscopic interactions.
The resulting properties of ferroelectrics~\cite{Choi:2025,Yang:2026} enable a detailed investigation of the effects of $U$ and $V$ on ferrons.

\begin{figure*}
\includegraphics[width=1.0\textwidth]{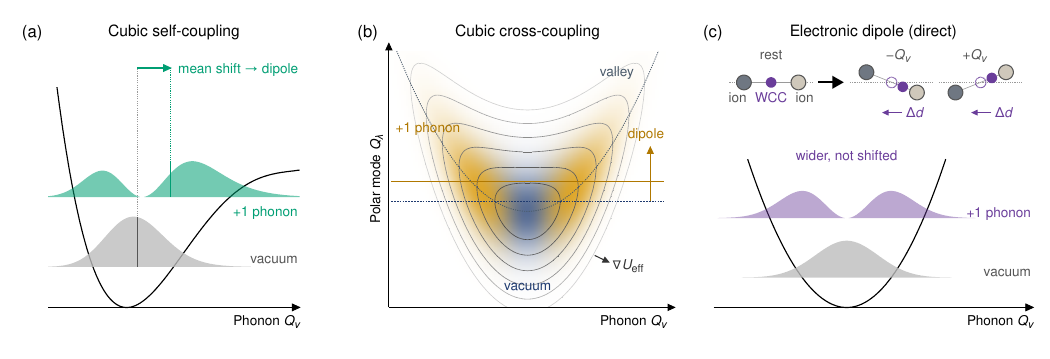}
\caption{
Microscopic origins of the ferron dipole moment.
The horizontal axis is $Q_\nu$ throughout.
For clarity, we use real normal coordinates with single-cell
normalization and suppress wave-vector labels.
The vertical axes indicate the effective potential energy $U_\text{eff}$ (black
curves) in (a) and (c), and the polar coordinate $Q_\lambda$
in (b).
Vacuum and one-phonon probability densities appear in
gray/green (a), blue/orange (b), and gray/purple (c).
(a) Solid vertical lines mark $\langle Q_\nu\rangle$ and
the green arrow indicates its shift.
Gray contours show $U_\text{eff}(Q_\nu,Q_\lambda)$, the black arrow
indicates $\nabla U_\text{eff}$, and the dotted parabola marks
$\partial U_\text{eff}/\partial Q_\lambda=0$.
Blue dashed and orange solid lines mark $\langle Q_\lambda\rangle$.
The orange arrow denotes the dipole.
(c) Gray and beige circles denote ions under different crystal fields.
Purple dots and dotted circles mark the Wannier charge
center (WCC) and its original position at rest, respectively.
Purple arrows show the in-plane dipole change $\Delta d$.
See the main text for details.
}
\label{fig:ferron-origins}
\end{figure*}

In this work, we develop a first-principles theory of ferrons and perform systematic {\it ab initio} calculations of their excitation energies and  dipole moments in the whole Brillouin zone (BZ). 
We determine momentum-dependent ferron dipole moments by directly diagonalizing dynamical matrices in electric fields. 
We independently develop a zero-field formulation based on higher-order BECs and lattice anharmonicity and demonstrate its equivalence to the finite-field approach. 
Applying both approaches to ferroelectric NbOI$_2$
as well as nonferroelectric ZnO and GaAs, we uncover two disparate origins of ferrons. 
The electronic contribution arises directly from higher-order BECs, whereas the structural one from anharmonic coupling to zone-center polar phonons. 
We further elucidate how local and non-local Hubbard interactions modify these effects. 
Our findings establish a first-principles foundation for ferron physics and extend the concept of ferrons to materials without ferroelectric orders.

We first establish two equivalent approaches 
to determining the electric dipole moment of a phonon, 
one based on lattice dynamics under a finite uniform electric field and the other on vibrational averages at zero field.
Consider an insulating crystal comprising $N$ primitive cells of
volume $\Omega$ in a uniform electric field $\mathbf{E}$.
The excitation energy $\varepsilon_{\mathbf{q}\nu}(\mathbf{E})$
is the energy required to add one phonon of wave vector $\mathbf{q}$
and branch $\nu$ at a given field.
Since the field couples to the total dipole
$\mathbf{d}=N\Omega\mathbf{P}$ through $-\mathbf{E}\cdot\mathbf{d}$,
the electric dipole moment per phonon is given by~\cite{Tang:2022a,Bauer:2023}
$
p_{\mathbf{q}\nu,\alpha}
=\langle d_\alpha\rangle_{1_{\mathbf{q}\nu}}
-\langle d_\alpha\rangle_{\rm vac}
=-{\partial\varepsilon_{\mathbf{q}\nu}}/
{\partial E_\alpha}|_{\mathbf{E}=0},
$
where $\alpha$ denotes a Cartesian component ($\alpha=x,y,z$)
and the second equality follows from the Hellmann--Feynman
theorem~\cite{Bauer:2023,Tang:2026}.
We refer to a phonon carrying a nonzero ${p}_{\mathbf{q}\nu}$
as a ferron.
Within the harmonic approximation,
$\varepsilon_{\mathbf{q}\nu}\simeq\hbar\omega_{\mathbf{q}\nu}$,
the dipole moment can be rewritten as~\cite{Tang:2022a}
\begin{equation}
p_{\mathbf{q}\nu,\alpha}
\simeq-\hbar\frac{d\omega_{\mathbf{q}\nu}(\mathbf{E})}
{dE_\alpha}\bigg\rvert_{\mathbf{E}=0},
\label{eq:pharm}
\end{equation}
which enables a direct first-principles determination of
ferron dipole moments.
At each field, we relax the atomic positions at fixed lattice
vectors by minimizing the electric enthalpy
functional~\cite{Souza:2002,Umari:2002}.
Diagonalizing the resulting dynamical matrices yields the
field-dependent phonon frequencies and hence the ferron
dipole moments.

To identify the microscopic mechanisms underlying the ferron
dipole moment, we now evaluate the change in the mean dipole
upon adding one phonon at zero field.
Expanding the dipole to second order in the mass-weighted
normal coordinates $Q_{\mathbf{q}\nu}$ of the zero-field
equilibrium structure gives
$
d_\alpha\simeq
d_\alpha^{(0)}
+\sqrt{N}\sum_{\{\lambda\}}
\mathcal{Z}_{\lambda,\alpha}Q_{\mathbf{0}\lambda}
+\frac{1}{2}\sum_{\mathbf{k}\rho\mu}
\mathcal{Z}_{\rho\mu,\alpha}(\mathbf{k})
Q_{-\mathbf{k}\rho}Q_{\mathbf{k}\mu},
$
where the sum over $\{\lambda\}$ is restricted to zone-center
optical modes.
Here, $\mathcal{Z}_{\lambda,\alpha}$ and
$\mathcal{Z}_{\rho\mu,\alpha}(\mathbf{k})$ are the mode
projections of the conventional BEC~\cite{Rabe:2007} and
its second-order~\cite{Jung:2026},
respectively.

Defining $\Delta\langle A\rangle\equiv
\langle A\rangle_{1_{\mathbf{q}\nu}}-\langle A\rangle_{\rm vac}$,
we express the ferron dipole moment in terms of the changes
in the first and second moments of the normal coordinates as
\begin{equation}
p_{\mathbf{q}\nu,\alpha}
\simeq
\sqrt{N}\sum_{\{\lambda\}}
\mathcal{Z}_{\lambda,\alpha}
\Delta\langle Q_{\mathbf{0}\lambda}\rangle
+\sum_{\mathbf{k}\rho\mu}
\frac{\mathcal{Z}_{\rho\mu,\alpha}(\mathbf{k})}{2}
\Delta\langle Q_{-\mathbf{k}\rho}Q_{\mathbf{k}\mu}\rangle.
\label{eq:p_avg}
\end{equation}
Evaluation of the second
moments in Eq.~\eqref{eq:p_avg} with respect to quantum harmonic number states of phonon mode $(\mathbf{q},\nu)$  results in 
$
\Delta\langle Q_{-\mathbf{k}\rho}Q_{\mathbf{k}\mu}\rangle
\simeq
\frac{\hbar}{2\omega_{\mathbf{q}\nu}}
\delta_{\rho\nu}\delta_{\mu\nu}
(\delta_{\mathbf{k},\mathbf{q}}+
\delta_{\mathbf{k},-\mathbf{q}}).
$
Through the quadratic term in $d_\alpha$, this increase can
generate a finite dipole moment even when the mean
ionic positions remain unchanged.

In the presence of lattice anharmonicity, the same increase
can also shift the mean coordinates of zone-center optical
modes~\cite{Liu:2018}, contributing to the first term in
Eq.~\eqref{eq:p_avg}.
By Ehrenfest's theorem, the mean force on each mode vanishes
in stationary states, yielding
$\Delta\langle\partial U_0/\partial Q_{\mathbf{0}\lambda}\rangle=0$,
where $U_0$ is the zero-field ionic potential.
Expanding $U_0$ to third order and using the harmonic second
moments, we obtain
$
\Delta\langle Q_{\mathbf{0}\lambda}\rangle
\simeq
-\frac{\hbar}{2\omega_{\mathbf{q}\nu}\sqrt{N}}
\frac{\Phi_{\nu\nu\lambda}(\mathbf{q})}
{\omega_{\mathbf{0}\lambda}^2},
$
where $\Phi_{\nu\mu\lambda}(\mathbf{q})
=\sqrt{N}\,\partial D_{\nu\mu}(\mathbf{q})/
\partial Q_{\mathbf{0}\lambda}$ denotes the cubic anharmonic
coupling, given by the variation of the dynamical matrix
with the zone-center mode coordinate.

Substituting these results into Eq.~\eqref{eq:p_avg},
we arrive at the microscopic decomposition,
\begin{equation}
p_{\mathbf{q}\nu,\alpha}
\simeq p^{\rm s}_{\mathbf{q}\nu,\alpha}
+p^{\rm e}_{\mathbf{q}\nu,\alpha}
\equiv
\frac{\hbar\widetilde{\mathcal Z}_{\nu,\alpha}(\mathbf{q})}
{2\omega_{\mathbf{q}\nu}}
+\frac{\hbar\mathcal{Z}_{\nu\nu,\alpha}(\mathbf{q})}
{2\omega_{\mathbf{q}\nu}},
\label{eq:pmain}
\end{equation}
where $\widetilde{\mathcal Z}_{\nu,\alpha}(\mathbf{q})
\equiv-\sum_{\{\lambda\}}
{\Phi_{\nu\nu\lambda}(\mathbf{q})
\mathcal{Z}_{\lambda,\alpha}}/
{\omega_{\mathbf{0}\lambda}^2}$.
As shown explicitly in the Supplemental Material
(SM)~\cite{supp}, Eq.~\eqref{eq:pmain} also follows from
Eq.~\eqref{eq:pharm} by accounting for both field-induced
ionic relaxation and the explicit field dependence of the
dynamical matrix at fixed ionic positions~\cite{Wang:2006}, thus demonstrating equivalence between the two approaches.

Equation~\eqref{eq:pmain} uncovers two disparate 
origins of the ferron dipole moment, one structural
($p^{\rm s}$) and the other electronic ($p^{\rm e}$),
as illustrated in Fig.~\ref{fig:ferron-origins}.
The structural dipole arises from cubic anharmonic coupling
to infrared-active zone-center modes.
In Fig.~\ref{fig:ferron-origins}(a), cubic self-coupling
$\frac{1}{6}\Phi_{\nu\nu\nu}Q_\nu^3$ renders the potential
of the excited polar mode asymmetric, so that adding
a phonon shifts $\langle Q_\nu\rangle$.
In Fig.~\ref{fig:ferron-origins}(b), the excited mode $\nu$
couples to a polar mode $\lambda(\neq\nu)$ through
$\frac{1}{2}\Phi_{\nu\nu\lambda}Q_\nu^2Q_\lambda$.
To leading order, minimizing $U_0$ with respect to $Q_\lambda$
gives $Q_\lambda=-\Phi_{\nu\nu\lambda}Q_\nu^2/
(2\omega_\lambda^2)$.
Opposite distortions of mode $\nu$ thus shift the minimum
along $Q_\lambda$ in the same direction, even if $\nu$ is
nonpolar.
Thus, the shifts in
$\langle Q_\nu\rangle$ and $\langle Q_\lambda\rangle$ in Figs.~\ref{fig:ferron-origins}(a) and (b) contribute
the `self'- and `cross'-couplings,
respectively.

The electronic dipole $p^{\rm e}$ arises directly from
the quadratic term $\mathcal{Z}_{\nu\nu,\alpha}Q_\nu^2/2$
in $d_\alpha$.
For the libration in Fig.~\ref{fig:ferron-origins}(c),
reflection across the horizontal mirror plane maps $Q_\nu$
to $-Q_\nu$, so that $U_0(Q_\nu)=U_0(-Q_\nu)$.
Adding a phonon thus broadens the probability density while
preserving $\langle Q_\nu\rangle=0$.
Opposite distortions $\pm Q_\nu$ produce the same in-plane
shift of the Wannier charge center~\cite{King-Smith:1993}
toward the lighter-colored ion, as explicitly demonstrated
by a simple two-site model in the SM~\cite{supp}.
By symmetry, the induced dipole component normal to the
mirror plane is odd in $Q_\nu$ and averages to zero,
whereas the in-plane component $\Delta d$ is even and
scales as $Q_\nu^2$.
The increase in $\langle Q_\nu^2\rangle$ therefore generates
$p^{\rm e}$ without requiring lattice anharmonicity or
field-induced structural relaxation.
This electronic dipole is the quantum counterpart of the
polarization induced by pairs of nonpolar phonon
modes~\cite{Jung:2026}.

Consequently, individual phonons in nonpolar, noncentrosymmetric crystals can carry finite $p_{\bf q \nu,\alpha}$.
For degenerate phonons, the field-induced perturbation must be diagonalized within the degenerate subspace.
In the long-wavelength limit, the nonanalytic contribution to the dynamical matrix~\cite{Pick:1970,Gonze:1997} introduces additional terms involving the field derivatives of the BECs and the electronic dielectric tensor, which contribute to the dipole moments of modes with nonzero longitudinal mode effective charges~\cite{supp}.
These considerations further clarify the symmetry requirements for ferrons.
In a nonmagnetic centrosymmetric crystal, the combined action of inversion and time reversal reverses the electric field while preserving the phonon wave vector.
The frequency of each nondegenerate phonon is therefore even in the field, forcing both $p^\text{s}$ and $p^\text{e}$ to vanish.
For such phonons to have dipole moments, broken inversion symmetry is thus essential~\cite{Bauer:2023}, whereas spontaneous polarization is not.

Having established the equivalence of finite-field lattice dynamics in Eq.~\eqref{eq:pharm} and the zero-field expansion in Eq.~\eqref{eq:pmain}, we now apply both approaches to three noncentrosymmetric crystals.
To examine whether ferrons require ferroelectric order or not, we compare ferroelectric NbOI$_2$, polar but nonferroelectric ZnO, and nonpolar GaAs.
In all three materials, the zero-field expansion closely reproduces the finite-field results.
We first present the results obtained using DFT$+U+V$~\cite{Lee:2020,Yang:2021} and subsequently discuss the pronounced effects of on-site and intersite Hubbard interactions on ferron dipole moments.
Computational details are provided in the SM~\cite{supp}.

\begin{figure}
\includegraphics[width=1.0\columnwidth]{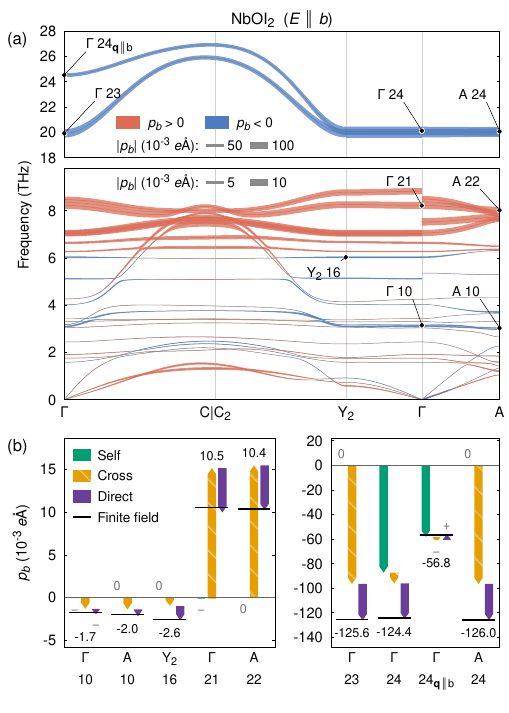}
\caption{
Ferron dipole moments ($p_b$) along the $b$ axis of NbOI$_2$.
(a) Zero-field phonon dispersion with ribbon widths proportional
to $|p_b|$, magnified tenfold for modes 1--22 (lower panel).
Red and blue denote positive and negative $p_b$,
respectively.
(b) Decomposition of $p_b$ for the modes marked
by black dots in (a).
Green, hatched orange, and purple bars represent contributions
from structural self- and cross-coupling, and the
direct electronic response, respectively, plotted cumulatively.
Black horizontal lines indicate the finite-field results.
The two panels use different vertical scales.
The subscript $\mathbf q\parallel b$ denotes the long-wavelength
limit along the $b$ axis.
Colors and line styles here apply for all figures hereafter.
}
\label{fig:NbI2O}
\end{figure}

We first consider bulk NbOI$_2$, a layered ferroelectric polarized along the $b$ axis~\cite{Abdelwahab:2022,Wu:2022}, showing ferron physics clearly~\cite{Choe:2026,Zhang:2026}.
The two highest-frequency branches carry the largest dipoles along this axis [Fig.~\ref{fig:NbI2O}(a)].
At $\Gamma$, modes 23 and 24 have nearly identical dipoles, $p_b=-125.6\times 10^{-3}$ and $-124.4\times 10^{-3}\,e$\AA, respectively, despite their distinct mechanisms [Fig.~\ref{fig:NbI2O}(b)].
Hereafter, dipole moments are given in units of $10^{-3}\,e$\AA~where $e$ is an electron charge.
The structural dipole arises entirely from cross-coupling for mode 23 and predominantly from self-coupling for mode 24.
In both cases, the electronic $p^\text{e}$ reinforces the structural one and accounts for nearly a quarter of the total.
The dipole of mode 24 also depends strongly on the direction of approach to $\Gamma$.
For $\mathbf q\to\mathbf 0$ along $b$, the electronic contribution changes sign and $p_b$ drops in magnitude by more than half, from $-124.4$ to $-56.8$.
At lower frequencies, the electronic contribution exceeds the structural one for mode 16 at $Y_2$ and partially cancels it for mode 21 at $\Gamma$ and mode 22 at $A$.

\begin{figure}
\includegraphics[width=1.0\columnwidth]{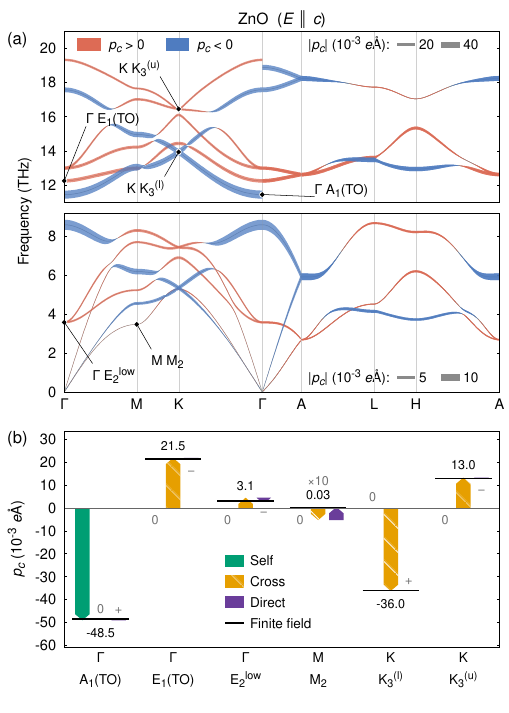}
\caption{
Ferron dipole moments ($p_c$) along the $c$ axis of wurtzite ZnO.
(a) 
Zero-field phonon dispersion with ribbon widths proportional
to $|p_c|$, magnified fourfold for lower panel.
(b) Decomposed $p_c$ for the marked modes, including the
lower and upper $K_3$ modes at 13.95 and 16.36~THz,
respectively.
The contributions to the $M_2$ dipole are magnified tenfold.
}
\label{fig:ZnO}
\end{figure}

We next consider wurtzite ZnO, a nonferroelectric with spontaneous polarization along the $c$ axis~\cite{Liu:2018}.
The structural contribution dominates $p_c$ for most modes marked in Fig.~\ref{fig:ZnO}(a).
Only the zone-center $A_1$ optical mode couples linearly to an electric field along $c$~\cite{Wu:2005}, reducing the sum in Eq.~\eqref{eq:pmain} to a single term.
This mode generates its own structural dipole through cubic self-coupling and mediates those of other modes through intermode coupling.
Coupling to the same $A_1$ mode can produce dipoles of either sign [Fig.~\ref{fig:ZnO}(b)].
At $\Gamma$, the $A_1(\mathrm{TO})$ and $E_1(\mathrm{TO})$ modes carry dipoles of $-48.5$ and $+21.5$, respectively.
Even the nonpolar $E_2^{\rm low}$ mode acquires a dipole of $+3.1$ predominantly through intermode coupling.
At $K$, the lower and upper $K_3$ modes carry dipoles of $-36.0$ and $+13.0$, respectively, despite belonging to the same irreducible representation.
For $M_2$, $p^\text{e}$ and $p^\text{s}$ contributions nearly cancel,
agreeing with the finite-field calculation.

\begin{figure}
\includegraphics[width=1.0\columnwidth]{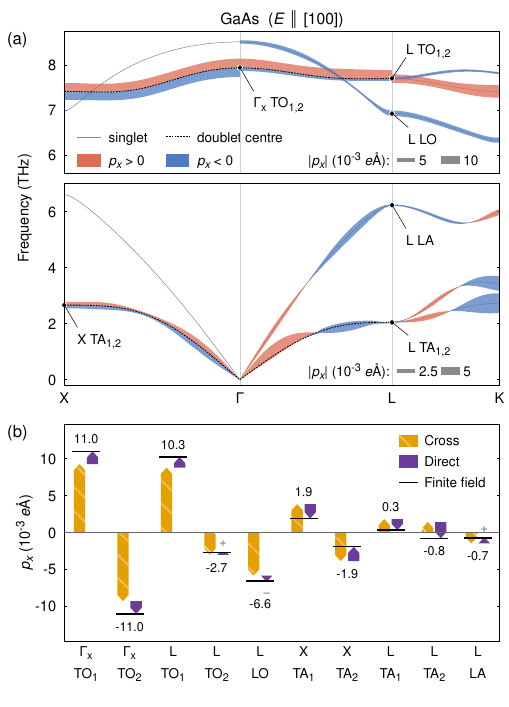}
\caption{
Ferron dipole moments ($p_x$) along $[100]$ in zincblende GaAs.
(a) Zero-field phonon dispersion with ribbon widths proportional
to $|p_x|$, magnified twofold for lower panel.
Solid and dashed lines indicate singlet dispersions and
doublet centers, respectively.
For each doublet, the upper and lower ribbons correspond to
modes 1 and 2, respectively, with $p_{x,1}\geq p_{x,2}$.
(b) Decomposition of $p_x$ for the marked modes.
Cubic self-coupling vanishes by symmetry for all ten modes.
Here, $\Gamma_x$ denotes the long-wavelength limit along $[100]$.
}
\label{fig:GaAs}
\end{figure}

Finally, we turn to zincblende GaAs, whose tetrahedral point group $T_d$ lacks inversion symmetry but forbids spontaneous polarization.
Both optical and acoustic phonons carry finite dipoles along $[100]$ [Fig.~\ref{fig:GaAs}(a)].
Cubic self-coupling vanishes by symmetry for all ten modes in Fig.~\ref{fig:GaAs}(b), leaving cross-coupling as the sole source of their $p^\text{s}$.
For the transverse optical doublet at $\Gamma_x$ ($\mathbf q\to\mathbf 0$ along $[100]$), the electronic and structural contributions reinforce each other, yielding $p_x=\pm11.0$.
For the transverse acoustic doublet at $X$, the electronic contribution cancels roughly half of the structural dipole, giving $p_x=\pm1.9$.
At $L$, the $\mathrm{TA}_1$ and $\mathrm{TA}_2$ modes both have positive structural and negative electronic dipoles.
The $p^\text{e}$ dominates only for $\mathrm{TA}_2$, so the two modes acquire opposite net dipoles of $+0.3$ and $-0.8$, respectively.
Thus, individual phonons can carry electric dipole moments even in the absence of both ferroelectric order and spontaneous polarization.

Given the crucial role of Hubbard interactions in ferroelectricity~\cite{Choi:2025}, we expect these interactions to substantially affect ferron properties as well.
To quantify their effects, we compare DFT and DFT$+U+V$ calculations for bulk NbOI$_2$ at their respective equilibrium structures.
Including $U$ and $V$ nearly doubles the band gap, agreeing well with an experiment and $GW$ approximation~\cite{Abdelwahab:2022} and reduces the magnitudes of the Nb and O BECs along $b$ by approximately 35\%~\cite{supp}.
The median $|p_b|$ across the 21 zone-center optical modes decreases by about 60\%.
For the Nb--O stretching mode $\Gamma_{24}$, $|p_b|$ decreases by 83\%, with the suppression of $p^\text{s}$ accounting for 95\% of this reduction.
For mode 16 at $Y_2$, the electronic contribution drives the reduction in $|p_b|$, while the structural contribution partially offsets it~\cite{supp}.
These findings demonstrate that electronic correlations can strongly modify both microscopic contributions to ferron dipole moments.

In summary, we derive new first-principles expressions for momentum-resolved ferron dipole moments and establish the equivalence of the finite-field and zero-field formulations. 
We uncover two distinct microscopic origins of ferrons, nonlinear electronic polarization and anharmonic coupling to infrared-active phonons. 
Our findings establish that ferrons require neither ferroelectric order nor lattice anharmonicity, extending ferron physics to nonpolar crystals with broken inversion symmetry.

\section*{Acknowledgments}
M.P, J. K. and Y.-W.S. were supported by the KIAS individual Grant No. QP110501, No. QP107701, and No. CG031509, respectively.
S.Y.P. was supported by the NRF grants funded by the Korea government (MSIT) (No. RS-2024-00358551) and by the Ministry of Education(No. RS-2021-NR060129).
Y-W.S. was also supported by the NRF grants funded by the Korea government (MSIT) No. RS-2026-25508298
and No. RS-2026-2562844.  
Computations were supported by CAC of KIAS.

\section*{Data availability}
The data that support the findings of this article are not
publicly available. The data are available from the authors
upon reasonable request.
Computational code is available at 
https://github.com/KIAS-CMT/DFT-U-V.

\clearpage

\onecolumngrid

\setcounter{table}{0}
\renewcommand{\thetable}{S\arabic{table}}%
\setcounter{figure}{0}
\renewcommand{\thefigure}{S\arabic{figure}}%
\setcounter{equation}{0}
\renewcommand{\theequation}{S\arabic{equation}}%
\renewcommand{\figurename}{Supplementary Fig}

\section{Supplementary Material}

\subsection{Field-derivative formulation of the ferron dipole moment}

We define the electric dipole moment carried by a phonon as the change in the total dipole moment of the crystal upon adding one phonon to the vibrational ground state, 
\begin{equation}
\label{eq:fd-exp}
p_{\mathbf{q}\nu,\alpha}=\langle d_\alpha\rangle_{1_{\mathbf{q}\nu}}-\langle d_\alpha\rangle_\text{vac}, 
\end{equation}
where $d_\alpha$ is the total dipole moment of the system. 
A uniform electric field couples to the crystal through $-\mathbf{E}\cdot\mathbf{d}$. 
By the Hellmann--Feynman theorem, the energy $E_n$ of an eigenstate $n$ satisfies $\partial E_n/\partial E_\alpha=-\langle d_\alpha\rangle_n$. 
Applying this relation to the one-phonon state and the phonon vacuum gives~\cite{Tang:2022a} 
\begin{equation}
\label{eq:fd-def}
p_{\mathbf{q}\nu,\alpha}
=
-\frac{\partial\varepsilon_{\mathbf{q}\nu}}
{\partial E_\alpha}\biggr|_{\mathbf{E}=0}
\simeq
-\hbar\frac{d\omega_{\mathbf{q}\nu}}
{dE_\alpha}\biggr|_{\mathbf{E}=0}, 
\end{equation}
where $\varepsilon_{\mathbf{q}\nu}(\mathbf{E})=E_{1_{\mathbf{q}\nu}}(\mathbf{E})-E_\text{vac}(\mathbf{E})$. 
In the harmonic approximation, this energy is $\hbar\omega_{\mathbf{q}\nu}(\mathbf{R}^\text{eq}(\mathbf{E}),\mathbf{E})$, where $\mathbf{R}^\text{eq}(\mathbf{E})$ denotes the equilibrium ionic positions at fixed lattice vectors. 
The total derivative accounts for both the explicit field dependence of the frequency and the change in the equilibrium structure \cite{Wang:2006}. 
To express this derivative in terms of zero-field quantities, we expand the effective ionic potential to first order in the electric field~\cite{Souza:2002}
\begin{equation}
U_\text{eff}=U_0-\sum_\alpha E_\alpha d_\alpha+O(E^2), 
\end{equation}
where $d_\alpha=N\Omega P_\alpha$. 
Here $N$ is the number of primitive cells in the system, $\Omega$ is the volume of each cell, and $P_\alpha$ is the $\alpha$ component of the zero-field polarization for the given ionic configuration. 

We expand the zero-field ionic potential $U_0$ in terms of the mass-weighted normal coordinates $Q_{\mathbf{q}\nu}$ as 
\begin{equation}
\label{eq:ionic-pot}
U_0=U_0(0)+\frac{1}{2}\sum_{\mathbf{q}\nu}\omega_{\mathbf{q}\nu}^2|Q_{\mathbf{q}\nu}|^2
+\frac{1}{6\sqrt{N}}\sum_{\mathbf{q},\mathbf{k},\mathbf{p}}^{\mathbf{q}+\mathbf{k}+\mathbf{p}=\mathbf{G}}\sum_{\nu,\mu,\lambda}\Phi_{\nu\mu\lambda}(\mathbf{q},\mathbf{k},\mathbf{p})Q_{\mathbf{q}\nu}Q_{\mathbf{k}\mu}Q_{\mathbf{p}\lambda}+\cdots. 
\end{equation}
The corresponding expansion of the dipole moment is~\cite{Liu:2018,Jung:2026}
\begin{equation}
\label{eq:dipole-exp}
d_\alpha=d_\alpha(0)+\sqrt{N}\sum_{\lambda\in\text{opt.}}\mathcal{Z}_{\lambda,\alpha}Q_{\mathbf{0}\lambda} 
+\frac{1}{2}\sum_{\mathbf{q}\nu\mu}\mathcal{Z}_{\nu\mu,\alpha}(\mathbf{q})Q_{-\mathbf{q}\nu}Q_{\mathbf{q}\mu}+\cdots. 
\end{equation}
Translational symmetry restricts the linear term to zone-center modes. 
Of these, only optical modes can contribute because a rigid translation of the neutral crystal leaves its dipole unchanged. 

In the zero-field phonon eigenbasis, the dynamical matrix is defined as
$
D_{\nu\mu}(\mathbf{q};Q,\mathbf{E})
=
\frac{\partial^2 U_{\rm eff}}
{\partial Q_{-\mathbf{q}\nu}\partial Q_{\mathbf{q}\mu}},
$
where $Q$ collectively denotes the normal coordinates. 
Here, $Q$ and $\mathbf{E}$ are treated as independent variables. 
We obtain the field-induced shifts of zone-center optical modes by minimizing $U_{\rm eff}$ with respect to the coordinates $Q_{\mathbf{0}\lambda}$ at fixed lattice vectors. 
To first order in the field, this gives 
\begin{equation}
Q_{\mathbf{0}\lambda}^\text{eq}(\mathbf{E})=\sqrt{N}\sum_\alpha\frac{\mathcal{Z}_{\lambda,\alpha}}{\omega_{\mathbf{0}\lambda}^2}E_\alpha+O\bigl(\sqrt{N}E^2\bigr). 
\label{eq:eq-shift}
\end{equation}
Since $Q_{\mathbf{0}\lambda}^\text{eq}/\sqrt{N}=O(E)$, the cubic term in $U_0$ and the quadratic term in $d_\alpha$ suffice to determine the linear field dependence of the dynamical matrix. 
Evaluating the $D_{\nu\mu}$ at the field-dependent equilibrium structure gives 
\begin{equation}
D_{\nu\mu}^\text{eq}(\mathbf{q};\mathbf{E})
\equiv
D_{\nu\mu}(\mathbf{q};Q^{\rm eq}(\mathbf{E}),\mathbf{E})
=\omega_{\mathbf{q}\nu}^2\delta_{\nu\mu}
+\underbrace{\frac{1}{\sqrt{N}}\sum_{\lambda\in\text{opt.}}\Phi_{\nu\mu\lambda}(\mathbf{q})Q_{\mathbf{0}\lambda}^\text{eq}(\mathbf{E})}_{\text{structural (ionic relaxation)}}
\;\underbrace{\vphantom{\sum_{\lambda\in\text{opt.}}}-\sum_\alpha E_\alpha\mathcal{Z}_{\nu\mu,\alpha}(\mathbf{q})}_{\text{electronic (fixed structure)}}
+O(E^2). 
\end{equation}
Since the field-induced equilibrium shift is confined to zone-center modes, momentum conservation selects the cubic couplings
$\Phi_{\nu\mu\lambda}(\mathbf{q})
\equiv
\Phi_{\nu\mu\lambda}(-\mathbf{q},\mathbf{q},\mathbf{0})$. 

For a nondegenerate mode, first-order perturbation theory and the chain rule give 
\begin{equation}
\frac{d\omega_{\mathbf{q}\nu}^{2}}{dE_\alpha}\biggr|_0
=
\frac{dD_{\nu\nu}^{\mathrm{eq}}(\mathbf{q};\mathbf{E})}
{dE_\alpha}\biggr|_0
=
\underbrace{
\vphantom{\sum_{\lambda\in\text{opt.}}}
\frac{\partial D_{\nu\nu}}{\partial E_\alpha}\biggr|_0
}_{\text{electronic}}
+
\underbrace{
\sum_{\lambda\in\mathrm{opt.}}
\frac{\partial D_{\nu\nu}}{\partial Q_{\mathbf{0}\lambda}}\biggr|_0
\frac{dQ_{\mathbf{0}\lambda}^{\mathrm{eq}}}{dE_\alpha}\biggr|_0
}_{\text{structural}}, 
\label{eq:dynmat-field-der}
\end{equation}
where $\bigr|_0$ denotes evaluation at the zero-field equilibrium ($Q=0$, $\mathbf{E}=0$). 
The two partial derivatives in Eq.~\eqref{eq:dynmat-field-der} are 
\begin{equation*}
\frac{\partial D_{\nu\nu}}{\partial E_\alpha}\biggr|_0
=
-\mathcal{Z}_{\nu\nu,\alpha}(\mathbf{q}),
\qquad
\frac{\partial D_{\nu\nu}}
{\partial Q_{\mathbf{0}\lambda}}\biggr|_0
=
\frac{\Phi_{\nu\nu\lambda}(\mathbf{q})}{\sqrt{N}}.
\end{equation*}

Combining these derivatives with the equilibrium response in Eq.~\eqref{eq:eq-shift} and using Eq.~\eqref{eq:fd-def}, we obtain 
\begin{equation}
p_{\mathbf{q}\nu,\alpha}
\simeq
-\hbar\frac{d\omega_{\mathbf{q}\nu}}{dE_\alpha}\biggr|_0
=
\frac{\hbar}{2\omega_{\mathbf{q}\nu}}
\Biggl(
\underbrace{
\vphantom{\sum_{\lambda\in{\text{opt.}}}}
\mathcal{Z}_{\nu\nu,\alpha}(\mathbf{q})
}_{
\text{electronic}
}\;
\underbrace{
-\sum_{\lambda\in{\text{opt.}}}
\frac{
\Phi_{\nu\nu\lambda}(\mathbf{q})\mathcal{Z}_{\lambda,\alpha}
}{
\omega_{\mathbf{0}\lambda}^2}
}_{
\text{structural}
}
\Biggr).
\label{eq:fd-dipole}
\end{equation}
The electronic contribution (first term) arises from the quadratic dependence of the dipole on atomic displacements and can remain finite in a harmonic lattice. 
The structural one (second term) arises from ionic relaxation. 
The field shifts the equilibrium coordinates of polar zone-center modes, and cubic coupling to these modes changes the frequency of the excited phonon. 
With $\widetilde{\mathcal{Z}}_{\nu,\alpha}({\bf q})
\equiv
-\sum_{\lambda\in\text{opt.}}
{\Phi_{\nu\nu\lambda}\left(\mathbf{q}\right)\mathcal{Z}_{\lambda,\alpha}}/
{\omega_{\mathbf{0}\lambda}^2}$, Eq.~\eqref{eq:fd-dipole} reproduces Eq. (3) in the main text. 

For a degenerate mode, we first diagonalize the total field derivative of the equilibrium dynamical matrix within the degenerate subspace for the chosen field direction. 
We then evaluate both contributions in the resulting eigenbasis. 


\subsection{Zero-field derivation from vibrational averages}

At zero field, define $\Delta\langle A\rangle\equiv\langle A\rangle_{1_{\mathbf{q}\nu}}-\langle A\rangle_{\text{vac}}$.
Equations~\eqref{eq:fd-exp} and~\eqref{eq:dipole-exp} give
\begin{equation}
\label{eq:fd-avg}
p_{\mathbf{q}\nu,\alpha}
=\sqrt{N}\sum_{\lambda\in\text{opt.}}
\mathcal{Z}_{\lambda,\alpha}\Delta\langle Q_{\mathbf{0}\lambda}\rangle
+\frac{1}{2}\sum_{\mathbf{k}\rho\mu}
\mathcal{Z}_{\rho\mu,\alpha}\left(\mathbf{k}\right)
\Delta\langle Q_{-\mathbf{k}\rho}Q_{\mathbf{k}\mu}\rangle
+\cdots.
\end{equation}
Here, $\mathcal{Z}_{\lambda,\alpha}$ and
$\mathcal{Z}_{\rho\mu,\alpha}(\mathbf{k})$ are the mode
projections of the conventional BEC~\cite{Rabe:2007} and
its second-order~\cite{Jung:2026},
respectively.
For a stationary state, Ehrenfest's theorem implies that the mean force on each zone-center optical mode vanishes.
Taking the difference between the one-phonon state and the vibrational ground state and using Eq.~\eqref{eq:ionic-pot} gives
\begin{equation}
\label{eq:force-balance}
0=\Delta\left\langle\frac{\partial U_0}{\partial Q_{\mathbf{0}\lambda}}\right\rangle
=\omega_{\mathbf{0}\lambda}^2\Delta\langle Q_{\mathbf{0}\lambda}\rangle
+\frac{1}{2\sqrt{N}}\sum_{\mathbf{k}\rho\mu}
\Phi_{\rho\mu\lambda}\left(\mathbf{k}\right)
\Delta\langle Q_{-\mathbf{k}\rho}Q_{\mathbf{k}\mu}\rangle
+\cdots.
\end{equation}
The change in the second moments contributes directly to the dipole in Eq.~\eqref{eq:fd-avg} and can also shift the mean coordinates through the cubic coupling in Eq.~\eqref{eq:force-balance}.
Retaining the terms shown in both equations, we evaluate the second moments in harmonic number states and determine the mean shifts to first order in the cubic coupling.

We express the mass-weighted normal coordinates in terms of phonon creation and annihilation operators as
\begin{equation}
Q_{\mathbf{k}\mu}=\sqrt{\frac{\hbar}{2\omega_{\mathbf{k}\mu}}}
\left(a_{\mathbf{k}\mu}+a^\dagger_{-\mathbf{k}\mu}\right),
\qquad
\left[a_{\mathbf{k}\mu},a^\dagger_{\mathbf{k}'\rho}\right]=\delta_{\mu\rho}\delta_{\mathbf{k},\mathbf{k}'}.
\end{equation}
Adding one phonon gives
\begin{equation}
\label{eq:sec-moment}
\Delta\langle Q_{-\mathbf{k}\rho}Q_{\mathbf{k}\mu}\rangle_{\rm harm}
=\frac{\hbar}{2\omega_{\mathbf{q}\nu}}
\delta_{\rho\nu}\delta_{\mu\nu}
\left(\delta_{\mathbf{k},\mathbf{q}}+\delta_{\mathbf{k},-\mathbf{q}}\right).
\end{equation}
Both $\mathcal{Z}_{\nu\nu,\alpha}\left(\mathbf{q}\right)$ and $\Phi_{\nu\nu\lambda}\left(\mathbf{q}\right)$ are even in $\mathbf{q}$ because the derivatives with respect to $Q_{-\mathbf{q}\nu}$ and $Q_{\mathbf{q}\nu}$ commute.
The two terms in parentheses in Eq.~\eqref{eq:sec-moment} therefore contribute equally, canceling the factor of $1/2$ in each sum even when $\mathbf{q}\equiv-\mathbf{q}$ modulo a reciprocal lattice vector.

The quadratic term in Eq.~\eqref{eq:fd-avg} gives the electronic contribution,
\begin{equation}
p^\text{e}_{\mathbf{q}\nu,\alpha}
=\frac{1}{2}\sum_{\mathbf{k}\rho\mu}
\mathcal{Z}_{\rho\mu,\alpha}\left(\mathbf{k}\right)
\Delta\langle Q_{-\mathbf{k}\rho}Q_{\mathbf{k}\mu}\rangle_{\rm harm}
=\frac{\hbar}{2\omega_{\mathbf{q}\nu}}\mathcal{Z}_{\nu\nu,\alpha}\left(\mathbf{q}\right).
\end{equation}
Substituting Eq.~\eqref{eq:sec-moment} into Eq.~\eqref{eq:force-balance} gives the shift in the mean coordinate,
$
\Delta\langle Q_{\mathbf{0}\lambda}\rangle
\simeq-\frac{\hbar}{2\omega_{\mathbf{q}\nu}\sqrt{N}}
\frac{\Phi_{\nu\nu\lambda}\left(\mathbf{q}\right)}{\omega_{\mathbf{0}\lambda}^2}.
$
The linear term in Eq.~\eqref{eq:fd-avg} then gives the structural contribution,
\begin{equation}
p^\text{s}_{\mathbf{q}\nu,\alpha}
=\sqrt{N}\sum_{\lambda\in\text{opt.}}
\mathcal{Z}_{\lambda,\alpha}\Delta\langle Q_{\mathbf{0}\lambda}\rangle
\simeq-\frac{\hbar}{2\omega_{\mathbf{q}\nu}}\sum_{\lambda\in\text{opt.}}
\frac{\Phi_{\nu\nu\lambda}\left(\mathbf{q}\right)\mathcal{Z}_{\lambda,\alpha}}
{\omega_{\mathbf{0}\lambda}^2}
\equiv 
\frac{\hbar}{2\omega_{\mathbf{q}\nu}}
\widetilde{\mathcal{Z}}_{\nu,\alpha}({\bf q}).
\end{equation}
The sum reproduces Eq.~\eqref{eq:fd-dipole} and also Eq. (3) of the main text.


\subsection{Nonanalytic correction}

As $\mathbf{q}\to\mathbf{0}$ along $\hat{\mathbf{q}}$, the longitudinal component of the phonon-induced polarization generates a macroscopic electric field. 
The resulting restoring force adds a direction-dependent nonanalytic correction (NAC) to the analytic zone-center dynamical matrix $D^\mathrm{an}$~\cite{Pick:1970,Gonze:1997}, 
\begin{equation}
D(\hat{\mathbf{q}})=D^\mathrm{an}+D^\mathrm{NA}(\hat{\mathbf{q}}),
\qquad
D^\mathrm{NA}_{\nu\mu}(\hat{\mathbf{q}})
=
\frac{
\left(\hat{\mathbf{q}}\cdot\boldsymbol{\mathcal{Z}}_\nu\right)^*
\left(\hat{\mathbf{q}}\cdot\boldsymbol{\mathcal{Z}}_\mu\right)
}{
\epsilon_0\Omega\,
\hat{\mathbf{q}}\cdot\boldsymbol{\epsilon}_\infty\cdot\hat{\mathbf{q}}
}.
\end{equation}
Here, $\boldsymbol{\mathcal{Z}}_\nu$ is the mode effective charge vector, $\epsilon_0$ is the vacuum permittivity, and $\boldsymbol{\epsilon}_\infty$ is the relative electronic dielectric tensor. 

We express $D^\mathrm{an}$ and $D^\mathrm{NA}$ in the eigenbasis of the full zero-field dynamical matrix $D(\hat{\mathbf{q}})$ and hold this basis fixed when taking derivatives. 
For a nondegenerate mode $\nu$, Eqs.~\eqref{eq:fd-def} and~\eqref{eq:dynmat-field-der} give 
\begin{equation}
p_{\nu,\alpha}(\hat{\mathbf{q}})
\simeq
-\frac{\hbar}{2\omega_\nu(\hat{\mathbf{q}})}
\frac{d}{dE_\alpha}
\left(D^\mathrm{an}_{\nu\nu}+D^\mathrm{NA}_{\nu\nu}\right)\biggr|_0,
\end{equation}
where the total derivative is taken along the field-dependent equilibrium path at fixed lattice vectors and fixed $\hat{\mathbf{q}}$. 

The field dependence of $D^\mathrm{NA}$ enters through the Born effective charges and the electronic dielectric tensor~\cite{Wang:2007}. 
Using the equilibrium response in Eq.~\eqref{eq:eq-shift}, we decompose the field derivative of the NAC into electronic and structural contributions, 
\begin{equation}
\frac{dD^\mathrm{NA}_{\nu\nu}}{dE_\alpha}\biggr|_0
=
\underbrace{
\vphantom{\sum_{\lambda\in\mathrm{opt.}}}
\frac{\partial D^\mathrm{NA}_{\nu\nu}}{\partial E_\alpha}\biggr|_0
}_{\text{electronic}}
+
\underbrace{
\sum_{\lambda\in\mathrm{opt.}}
\frac{\partial D^\mathrm{NA}_{\nu\nu}}
{\partial Q_{\mathbf{0}\lambda}}\biggr|_0
\frac{\sqrt{N}\mathcal{Z}_{\lambda,\alpha}}
{\omega_{\mathbf{0}\lambda}^2}
}_{\text{structural}},
\end{equation}
where $\lambda$ labels the optical eigenmodes of $D^\mathrm{an}$ at zero field. 

\subsection{A simple model for Wannier change center movement}

Let's first consider the isolated molecular geometry of Fig. 1(c), with the equilibrium bond along $x$ and the horizontal mirror plane at $z=0$. After discussing this case, we will turn to a full periodic example. 
With this geometry, we consider two atoms $A$ and $B$ located at
$\mathbf R_A=(-a/2,0,0)$ and
$\mathbf R_B=(+a/2,0,0)$ with two localized, orthonormal atomic $s$-like orbitals,
$\phi_A(\mathbf r)=\phi(\mathbf{r}-\mathbf{R}_A)$,
and
$\phi_B(\mathbf r)=\phi(\mathbf{r}-\mathbf{R}_B)$, where $a>0$.
We note that $\langle A|\hat{x}|A\rangle=-a/2$, $\langle B|\hat{x}|B\rangle=+a/2$ and $\langle A|\hat{x}|B\rangle =0$
where $\hat{x}$ is a position operator.
For this geometry, let's introduce a librational motion such that
the two atoms undergo opposite vertical displacements as shown in Fig. 1(c),
$\mathbf R_A(Q_\nu)=\left(-a/2,0,-cQ_\nu\right)$ and 
$\mathbf R_B(Q_\nu)=\left(+a/2,0,+cQ_\nu\right)$ where $0<c<1$ and $Q_\nu >0$.
These are the rectilinear displacements associated with a librational normal mode of $Q_\nu$.
Under horizontal mirror reflection, $M_z:(x,z,Q_\nu)\rightarrow(x,-z,-Q_\nu)$.
Then, consider the general two-site electronic Hamiltonian with $Q_\nu$
in an atomic basis $(|A\rangle,|B\rangle)^\top$,
\begin{equation}
    H(Q_\nu)=
\begin{pmatrix}
\epsilon_A(Q_\nu)&-t(Q_\nu)\\
-t(Q_\nu)&\epsilon_B(Q_\nu)
\end{pmatrix},
\label{eq:two-site-H1}
\end{equation}
where $\epsilon_X(Q_\nu)$ $(X=A,B)$ and $t(Q_\nu)$ are an onsite energy and inter-site hopping with $Q_\nu$, respectively.
Since the $M_z$ preserves each atomic identity 
and transforms $Q_\nu$ into $-Q_\nu$, all three matrix elements are even functions of $Q_\nu$ in this $s$-orbital model.
Thus, up to quadratic displacements,
$\epsilon_X(Q_\nu)\simeq\epsilon_X^0+\kappa_X Q_\nu^2/2$
and $t(Q_\nu)\simeq t_0+t_2 Q_\nu^2/2$ where $\kappa_X>0$ and $t_0>0$, .
Here, in general, $\epsilon_A^0\neq \epsilon_B^0$ and $\kappa_A\neq\kappa_B$ for disparate ions $A$ and $B$
because each one has an inequivalent surrounding crystal environment
and because $M_z$ does not impose equivalence between themselves.

For a simplest case, 
we assume $\epsilon_A\simeq\epsilon_B$ and $\kappa_A>\kappa_B>0$.
After removing the common energy shift, with an energy difference between two on-site energies, 
$
  \Delta(Q_\nu)=[{\epsilon_A(Q_\nu)-\epsilon_B(Q_\nu)}]/{2}
\simeq{\Delta\kappa}Q_\nu^2/{2},  
$
Eq.~\eqref{eq:two-site-H1} can be rewritten as,
\begin{equation}
    H(Q_\nu)=
\begin{pmatrix}
\Delta(Q_\nu)&-t(Q_\nu)\\
-t(Q_\nu)&-\Delta(Q_\nu)
\end{pmatrix},
\label{eq:two-site-H2}
\end{equation}
where $\Delta\kappa=(\kappa_A-\kappa_B)/2$.
Equation~\eqref{eq:two-site-H2} has a ground-state 
energy of 
$E_G(Q_\nu)=-\sqrt{{t(Q_\nu)^2+\Delta(Q_\nu)^2}}$
and a corresponding eigenstate of
$|\psi(Q_\nu)\rangle=c_A(Q_\nu)|A\rangle+c_B(Q_\nu)|B\rangle$,
where 
$|c_A(Q_\nu)|^2=\frac{1}{2}\left[1+\Delta(Q_\nu)/E_G(Q_\nu)\right]$
and
$|c_B(Q_\nu)|^2=\frac{1}{2}\left[1-\Delta(Q_\nu)/E_G(Q_\nu)\right]$.
Then, Wannier charge center (WCC) with $Q_\nu$, $x_{\rm W}(Q_\nu)$, can be written as
\begin{equation}
   x_{\rm W}(Q_\nu) =\langle\psi(Q_\nu)|\hat{x}|\psi(Q_\nu)\rangle
    =\frac{a}{2}\frac{\Delta(Q_\nu)}{\sqrt{\Delta(Q_\nu)^2+t(Q_\nu)^2}}
\simeq \frac{a\Delta\kappa}
{4t_0}Q_\nu^2+{\mathcal O}(Q_\nu^4).
\label{eq:WCC}
\end{equation}
From this,
$x_{\rm W}(Q_\nu=0)=0$
and $\Delta x_{\rm W}(\pm Q_\nu)=
x_{\rm W}(\pm Q_\nu)-x_{\rm W}(0)\sim Q_\nu^2 
$ as shown in Fig. 1(c). 

For a general case of $\epsilon_A^0\neq \epsilon_B^0$ and $\kappa_A\neq\kappa_B$, using equations above, it is straightforward to confirm $x_{\rm W}(0)=a\Delta_0/(2D_0)$ 
where $D_0=\sqrt{\Delta_0^2+t_0^2}$
and $\Delta_0=(\epsilon_A^0-\epsilon_B^0)/2$.
For $\Delta_0>0$, the WCC is located at a position closer to ion $B$. 
Then, with $Q_\nu\neq 0$, we can immediately obtain
$\Delta x_{\rm W}(Q_\nu)=\frac{at_0}{4D_0^3}
\left(t_0\Delta\kappa-\Delta_0t_2\right)Q_\nu^2
+{\mathcal O}(Q_\nu^4)$.
Since the hopping amplitude typically decreases with increasing interatomic distance, $t_2<0$. 
Thus, for $\Delta_0\geq0$ and $\Delta\kappa>0$, opposite distortions $\pm Q_\nu$ shift the WCC equally toward ion $B$ from its equilibrium position, as illustrated in Fig.~1(c).

We now consider a one-dimensional chain composed of the two-site model discussed above, where atoms $A_n$ and $B_n$ in the $n$-th unitcell locate at 
${\bf R}_{nA}=(nL-a/2,0,-cu)$ and ${\bf R}_{nB}=(nL+a/2,0,+cu)$, respectively, where $u\equiv Q_{\boldsymbol{0}\nu}/\sqrt{N}$ is a uniform mass-weighted mode and $N$ a number of unitcells. The period is $L=a+b$ where $b>0$ so that a bond length between atom $B_n$ and $A_{n+1}$ is $b$ and a hopping between them is given as $v(u)\simeq v_0+v_2 u^2/2$. All other expressions follow from those above by replacing $Q_\nu$ with $u$. 
Then, the system Hamiltonian can be written as 
\begin{equation}
H(k,u)=
\begin{pmatrix}
\Delta(u)&-f(k,u)\\
-f^*(k,u)&-\Delta(u)
\end{pmatrix},
\label{eq:periodic_H}
\end{equation}
where $f(k,u)=t(u)+v(u)e^{-ikL}$ and $k$ a crystal momentum. 
The occupied band from Eq.~\eqref{eq:periodic_H} has an energy $E_-(k)=-\sqrt{\Delta(u)^2+f(k,u)^2}$
and a cell-periodic part of Bloch wavefunction of $|\psi_{-,k}\rangle$ is $|u_{-,k}\rangle=e^{-ik\hat{x}}|\psi_{-,k}\rangle$.
Following standard procedures~\cite{King-Smith:1993, Fuchs:2021}, we can evaluate the WCC with $u$ using 
$
    x_W=\frac{L}{2\pi}\int^{\pi/L}_{-\pi/L}
    i\langle u_{-,k}|\partial_k u_{-,k}\rangle dk~~(\text{mod}~L).
$
To obtain asymptotic expressions, we assume a weakly dimerized limit, $a-b=\delta\,(\ll 1)$ such that $t_0\simeq t_d(1+\beta\delta)$ and $v_0\simeq t_d (1-\beta\delta)$ where $t_d>0$ and $\beta>0$. 
For finite $\Delta_0$, expanding Eq.~\eqref{eq:periodic_H} to second order in $u$ and first order in $\delta$ yields a WCC displacement $\Delta x_W(u)\propto\delta u^2$, consistent with Fig.~1(c).

\subsection{Computational methods}

We used Quantum ESPRESSO~\cite{Giannozzi:2009,Giannozzi:2017} with scalar-relativistic norm-conserving pseudopotentials from PseudoDojo (PBE SR v0.5, stringent set)~\cite{Setten:2018}.
The exchange-correlation functional was rev-vdW-DF2~\cite{Hamada:2014,Kim:2017} for NbOI$_2$ and PBE~\cite{Perdew:1996} for ZnO and GaAs.
We determined the on-site ($U$) and intersite ($V$) Hubbard parameters self-consistently at zero field using eACBN0~\cite{Lee:2020}.
Table~\ref{tab:computational-parameters} lists the obtained values of $U$ and $V$, which we held fixed throughout the finite-field and frozen-phonon calculations.
In NbOI$_2$, we applied $U$ only to the Nb $4d$ orbitals.

We obtained the ferron dipole moments from finite-field lattice dynamics [Eq.~\eqref{eq:fd-def}].
At each applied field, we relaxed the internal coordinates at fixed lattice vectors before computing the dynamical matrix.
To avoid ambiguities in matching phonon branches near crossings or degeneracies, we evaluated the field derivative of the dynamical matrix by central differences about zero field.
We projected this derivative onto the zero-field phonon eigenvectors and diagonalized the resulting matrix within each degenerate subspace.
In the linear-response limit, this procedure yields the same dipole moments as direct finite differences of phonon frequencies along consistently matched branches.

For the selected modes in Figs.~2--4 of the main text, we used the zero-field expansion [Eq.~\eqref{eq:fd-dipole}] to separate the structural and electronic contributions.
We obtained the structural term by combining cubic couplings from frozen-phonon forces with the linear field response of the zone-center optical modes.
The Berry-phase polarizations~\cite{King-Smith:1993} of the same displaced structures yielded the quadratic dipole coefficients for the direct term.
For degenerate modes, we evaluated both contributions in a common eigenbasis of the total dipole operator.
Both approaches included the field dependence of the nonanalytic correction in the long-wavelength limit.

We interpolated the phonon dispersions from the $\mathbf{q}$ points sampled for each material and computed the selected modes directly (Table~\ref{tab:computational-parameters}).
For NbOI$_2$, we used finite displacements in five nondiagonal supercells~\cite{Lloyd-Williams:2015} to sample the 16 wave vectors commensurate with a $1\times4\times2$ supercell of the $C$-centered conventional cell.
We used density-functional perturbation theory~\cite{Wang:2006} for the ZnO and GaAs dispersions.
For the electronic calculation at $K$ in ZnO, we used finite displacements in a threefold supercell with a $\mathbf{k}$ mesh folded from a $9\times9\times6$ primitive-cell mesh.

\begin{table*}[h]
\centering\small
\caption{Computational settings and self-consistent Hubbard parameters for the ferron dipole calculations.
Only nonzero values of $U$ and $V$ are listed.
In NbOI$_2$, $V$ couples Nb~$4d$ orbitals to O~$2p$ and I~$5p$ orbitals.
In ZnO, $V$ couples Zn~$3d$ and O~$2p$ orbitals.
For Ga--As pairs, the Ga orbital is listed first.}
\label{tab:computational-parameters}
\setlength{\tabcolsep}{3pt}
\renewcommand{\arraystretch}{1.22}
\begin{tabular*}{\textwidth}{@{\extracolsep{\fill}}lccc@{}}
\hline\hline
Parameter & NbOI$_2$ & ZnO & GaAs \\
\hline
Wave-function cutoff (Ry) & 120 & 120 & 160 \\
Primitive-cell $\mathbf{k}$ mesh for dispersions & $8\times8\times4$ & $8\times8\times6$ & $12\times12\times12$ \\
$\mathbf{q}$ sampling for interpolation & 16 points & $4\times4\times3$ & $4\times4\times4$ \\
Selected $\mathbf{q}$ points & $\Gamma$, $A$, $Y_2$ & $\Gamma$, $M$, $K$ & $\Gamma_x$, $L$, $X$ \\
Treatment of selected $\Gamma$ modes & Analytic and $\mathbf{q}\parallel b$ & $K\to\Gamma$ & $\mathbf{q}\parallel [100]$ \\
Applied field (mV/\AA) & $E_b=\pm3.64$ & $E_c=\pm7.27$ & $E_x=\pm18.18$ \\
\noalign{\vskip 2pt\hrule height 0.3pt\vskip 2pt}
Intersite cutoff (\AA) & 3.0 & 2.5 & 3.0 \\
On-site $U$ (eV) & 0.740 (Nb $4d$) & 15.036 (Zn $3d$) & 0.332 (Ga $p$) \\
& & 8.210 (O $2p$) & 1.963 (As $p$) \\
\noalign{\vskip 2pt}
Intersite $V$ (eV) & 1.433 (short Nb--O) & 3.163 (axial Zn--O) & 0.902 ($ss$), 1.298 ($sp$) \\
& 1.217 (long Nb--O) & 3.175 (tilted Zn--O) & 0.789 ($ps$), 1.632 ($pp$) \\
& 1.348--1.351 (Nb--I) & & \\
\hline\hline
\end{tabular*}
\end{table*}
\FloatBarrier

\subsection{Effects of on-site and intersite Hubbard interactions in \texorpdfstring{$\text{NbOI}_2$}{NbOI2}}

We relaxed the internal coordinates of NbOI$_2$ separately with and without Hubbard interactions.
In the DFT$+U+V$ calculation, we held the self-consistent parameters in Table~\ref{tab:computational-parameters} fixed during the final relaxation.
We evaluated the band gap of each relaxed structure on a $12\times12\times6$ electronic $\mathbf{k}$ mesh. 
We obtained $Z^*_{bb}$ by central finite differences of the forces along $b$ at fixed ionic positions using auxiliary fields of $E_b=\pm1.82$~mV/\AA. 

At the respective equilibrium structures, the DFT$+U+V$ band gap is nearly twice the DFT value (Table~\ref{tab:nboi2-gap-charge}). 
Along the polar $b$ axis, the magnitudes of the Born effective charges decrease by 36\% for Nb and 34\% for O. 
The axial charge at I(2) changes sign but remains below $0.1\,e$ in magnitude. 

Hubbard interactions reduce $|p_b|$ for nearly all 21 zone-center optical modes, lowering the median by about 60\%.

For the Nb--O stretching mode $\Gamma_{24}$, $|p_b|$ decreases by 83\%, with the structural term accounting for 95\% of the reduction (Table~\ref{tab:nboi2-dipoles}).
A one-third decrease in $|\mathcal{Z}_{24,b}|$ (Table~\ref{tab:nboi2-gap-charge}) and hardening from 12.33 to 20.13~THz suppress the self-coupling contribution.
The combined contribution mediated by $\Gamma_8$ and $\Gamma_{10}$ nearly vanishes.
For $Y_2(16)$, the electronic term drives the reduction and the structural term partially offsets it.

Both terms reverse sign for two modes in Table~\ref{tab:nboi2-dipoles}.
For $\Gamma_5$, $|\mathcal{Z}_{5,b}|$ falls by 81\% (Table~\ref{tab:nboi2-gap-charge}), while the frequency changes by only 1\%.
The structural term accounts for 87\% of the shift from negative to positive $p_b$, largely because the negative contribution from $\Gamma_8$ and $\Gamma_{10}$ weakens.
For $\Gamma_{10}\to\Gamma_8$, the linear mode effective charge barely changes in magnitude (Table~\ref{tab:nboi2-gap-charge}), yet the quadratic mode effective charge reverses sign.
The electronic term accounts for 70\% of the shift from positive to negative $p_b$ (Table~\ref{tab:nboi2-dipoles}).

\begin{table*}[h]
\centering\small
\caption{Band gap, Born effective charges $Z^*_{bb}$, and magnitudes of linear mode effective charges
$|\mathcal{Z}_{\lambda,b}|$ in bulk NbOI$_2$.
I(1) and I(2) denote the two inequivalent iodine sites.
Arrows connect modes matched by eigenvector overlap from DFT to DFT$+U+V$.
$\Gamma_{24}^{\parallel b}$ uses the longitudinal eigenvector for $\mathbf{q}\to 0$ along $b$.
Differences ($\Delta$) are DFT$+U+V$ minus DFT, evaluated before rounding.
}
\label{tab:nboi2-gap-charge}
\setlength{\tabcolsep}{3pt}
\renewcommand{\arraystretch}{1.09}
\begin{tabular*}{\textwidth}{@{\extracolsep{\fill}}lrrrrrrrrrr@{}}
\hline\hline
& & \multicolumn{4}{c}{$Z^*_{bb}$ ($e$)}
& \multicolumn{5}{c}{$|\mathcal{Z}_{\lambda,b}|$ ($e/\sqrt{\mathrm{amu}}$)} \\[1pt]
\cline{3-6}\cline{7-11}
\noalign{\vskip 2pt}
Method & Band gap (eV) & Nb & O & I(1) & I(2) & $\Gamma_{24}$ & $\Gamma_{24}^{\parallel b}$ & $\Gamma_5$ & $\Gamma_8\to\Gamma_{10}$ & $\Gamma_{10}\to\Gamma_8$ \\
\hline
DFT       & $0.724$  & $+9.05$ & $-8.70$ & $-0.26$ & $-0.09$ & $3.291$ & $3.347$ & $0.105$ & $0.620$ & $0.038$ \\
DFT$+U+V$ & $1.426$  & $+5.81$ & $-5.74$ & $-0.11$ & $+0.04$ & $2.198$ & $2.199$ & $0.020$ & $0.073$ & $0.038$ \\
$\Delta$  & $+0.702$ & $-3.24$ & $+2.97$ & $+0.15$ & $+0.13$ & $-1.094$ & $-1.148$ & $-0.085$ & $-0.547$ & $\simeq 0$ \\
\hline\hline
\end{tabular*}
\end{table*}

\begin{table*}[h]
\centering\small
\caption{Ferron dipoles along $b$ in relaxed bulk NbOI$_2$ ($10^{-3}\,e$\,\AA{} per phonon).
$\Delta$ denotes DFT$+U+V$ minus DFT. The last column uses DFT as the reference. Sums and differences use unrounded values.
The short-range terms are grouped by the mediating $\Gamma$ modes. Rest sums the remaining modes.
The DFT modes $\Gamma_8$ and $\Gamma_{10}$ correspond to $\Gamma_{10}$ and $\Gamma_8$ in DFT$+U+V$, respectively.
$\Gamma_{24}$ denotes the analytic zone-center mode and $\Gamma_{24}^{\parallel b}$
the longitudinal limit for $\mathbf{q}\to 0$ along $b$.
Each nonanalytic correction (NAC) row gives the explicit contribution already included in the row above.
Including the changes in eigenvector and frequency, $|p_b|$ in the longitudinal limit is
71.1\% smaller in DFT and 54.3\% smaller in DFT$+U+V$ than at analytic $\Gamma$.
}
\label{tab:nboi2-dipoles}
\setlength{\tabcolsep}{2.5pt}\renewcommand{\arraystretch}{1.16}
\begin{tabular*}{\textwidth}{@{\extracolsep{\fill}}llrrrrrrrr@{}}
\hline\hline
& & \multicolumn{1}{c}{$f$} & \multicolumn{3}{c}{Short-range structural terms} & \multicolumn{3}{c}{Ferron dipole} & Drop in \\
\cline{4-6}\cline{7-9}
Mode & Method & (THz) & $\Gamma_{24}$ & $\Gamma_8+\Gamma_{10}$ & Rest & $p^\text{s}$ & $p^\text{e}$ & Total $p_b$ & $|p_b|$ \\
\hline
$\Gamma_{24}$ & DFT & $12.33$ & $-350.94$ & $-327.31$ & $-17.89$ & $-696.14$ & $-58.69$ & $-754.83$ &  \\
& DFT$+U+V$ & $20.13$ & $-87.44$ & $-7.41$ & $-1.33$ & $-96.18$ & $-28.92$ & $-125.11$ &  \\
& $\Delta$ & $+7.80$ & $+263.50$ & $+319.90$ & $+16.56$ & $+599.95$ & $+29.77$ & $+629.72$ & $83.4\%$ \\
\noalign{\vskip 2.5pt\hrule height 0.25pt\vskip 2.5pt}
$\Gamma_{24}^{\parallel b}$ & DFT & $21.78$ & $-206.09$ & $-192.22$ & $-10.44$ & $-230.65$ & $+12.20$ & $-218.45$ &  \\
\multicolumn{6}{r}{\footnotesize NAC contribution} & {\footnotesize $+178.10$} & {\footnotesize $+46.72$} & {\footnotesize $+224.82$} &  \\
& DFT$+U+V$ & $24.52$ & $-71.88$ & $-6.11$ & $-1.08$ & $-60.70$ & $+3.51$ & $-57.19$ &  \\
\multicolumn{6}{r}{\footnotesize NAC contribution} & {\footnotesize $+18.37$} & {\footnotesize $+27.30$} & {\footnotesize $+45.67$} &  \\
& $\Delta$ & $+2.74$ & $+134.21$ & $+186.11$ & $+9.37$ & $+169.95$ & $-8.69$ & $+161.26$ & $73.8\%$ \\
\multicolumn{6}{r}{\footnotesize $\Delta$ in NAC contribution} & {\footnotesize $-159.73$} & {\footnotesize $-19.42$} & {\footnotesize $-179.15$} &  \\
\noalign{\vskip 2.5pt\hrule height 0.25pt\vskip 2.5pt}
$\Gamma_{5}$ & DFT & $1.77$ & $-0.62$ & $-2.44$ & $0.05$ & $-3.01$ & $-0.09$ & $-3.10$ &  \\
& DFT$+U+V$ & $1.76$ & $0.55$ & $-0.17$ & $-0.29$ & $0.09$ & $0.36$ & $0.45$ &  \\
& $\Delta$ & $-0.02$ & $+1.17$ & $+2.26$ & $-0.33$ & $+3.10$ & $+0.45$ & $+3.55$ & $85.4\%$ \\
\noalign{\vskip 2.5pt\hrule height 0.25pt\vskip 2.5pt}
$\Gamma_{8}$ & DFT & $2.50$ & $-70.46$ & $-65.63$ & $-4.33$ & $-140.42$ & $-13.50$ & $-153.92$ &  \\
$\Gamma_{10}$ & DFT$+U+V$ & $3.15$ & $-0.81$ & $-0.21$ & $-0.30$ & $-1.32$ & $-0.56$ & $-1.89$ &  \\
& $\Delta$ & $+0.65$ & $+69.64$ & $+65.42$ & $+4.03$ & $+139.10$ & $+12.94$ & $+152.03$ & $98.8\%$ \\
\noalign{\vskip 2.5pt\hrule height 0.25pt\vskip 2.5pt}
$\Gamma_{10}$ & DFT & $2.95$ & $0.23$ & $-0.41$ & $0.24$ & $0.06$ & $0.11$ & $0.17$ &  \\
$\Gamma_{8}$ & DFT$+U+V$ & $3.04$ & $-0.06$ & $-0.15$ & $0.18$ & $-0.03$ & $-0.10$ & $-0.13$ &  \\
& $\Delta$ & $+0.09$ & $-0.29$ & $+0.26$ & $-0.06$ & $-0.09$ & $-0.21$ & $-0.30$ & $24.3\%$ \\
\noalign{\vskip 2.5pt\hrule height 0.25pt\vskip 2.5pt}
$A_{22}$ & DFT & $7.41$ & $23.20$ & $13.98$ & $0.78$ & $37.97$ & $-5.80$ & $32.16$ &  \\
& DFT$+U+V$ & $8.02$ & $14.83$ & $0.42$ & $0.22$ & $15.48$ & $-5.24$ & $10.24$ &  \\
& $\Delta$ & $+0.61$ & $-8.37$ & $-13.55$ & $-0.56$ & $-22.49$ & $+0.56$ & $-21.93$ & $68.2\%$ \\
\noalign{\vskip 2.5pt\hrule height 0.25pt\vskip 2.5pt}
$Y_2\,(16)$ & DFT & $5.69$ & $3.57$ & $-4.89$ & $1.60$ & $0.28$ & $-5.18$ & $-4.91$ &  \\
& DFT$+U+V$ & $6.03$ & $-1.32$ & $-0.64$ & $0.96$ & $-1.00$ & $-1.67$ & $-2.67$ &  \\
& $\Delta$ & $+0.35$ & $-4.89$ & $+4.26$ & $-0.65$ & $-1.28$ & $+3.52$ & $+2.23$ & $45.5\%$ \\
\hline\hline
\end{tabular*}
\end{table*}

\end{document}